\documentclass[11pt,a4paper]{article}
\usepackage[margin=1in]{geometry}
\usepackage[authoryear,round]{natbib}
\usepackage{authblk}
\usepackage{microtype}

\usepackage{graphicx}
\usepackage{subcaption}
\usepackage{amsmath}
\usepackage{amssymb}
\usepackage{color}
\usepackage{multirow}
\usepackage{array}
\usepackage{colortbl}
\usepackage{diagbox}
\usepackage{rotating}
\usepackage{booktabs}
\usepackage{overpic}
\usepackage{bbding}
\usepackage{bm}
\usepackage{adjustbox}
\usepackage[marginal]{footmisc}
\usepackage[hidelinks]{hyperref}

\definecolor{mygray}{gray}{.92}

\newcommand{\ket}[1]{\lvert #1\rangle}

\graphicspath{{./}}
\DeclareGraphicsExtensions{.jpg,.pdf,.png}

\begin{document}

\title{Quantum-Enhanced RainNet: A Hybrid Quantum-Classical Framework for Pixel-Level Segmentation of Hourly Heavy-Rainfall Events}

\author[1,2]{Zhaowei Li\thanks{These authors contributed equally to this work.}}
\author[1,2]{Yixiong Chen\protect\footnotemark[1]}
\author[3]{Yin Tao\protect\footnotemark[1]}
\author[1,2]{Tianqi Zong}
\author[1,2]{Jianjian Gao}
\author[3]{Jiaqi Chen}
\author[3]{Xinyuan Qin}
\author[1,2]{Qiankun Wang}
\author[1,2]{Junhe Wang}
\author[1,2]{Jiping Fu}
\author[1,2]{Shengbin Wang\thanks{Corresponding author: wangshengbin@chinatelecom.cn}}
\author[1,2]{Hantao Sun\thanks{Corresponding author: sunhantao@chinatelecom.cn}}
\affil[1]{China Telecom Quantum Information Technology Group Co., Ltd., Hefei 230088, China}
\affil[2]{Quantum Research Institute of China Telecom, Hefei 230088, China}
\affil[3]{Hefei Meteorological Quantum Technology Innovation Research Center, Hefei 230088, China}
\renewcommand{\Affilfont}{\small}
\date{}
\maketitle

\begin{abstract}
Accurate nowcasting of heavy rainfall remains difficult because convective extremes evolve abruptly, are highly non-stationary, and occupy only a small fraction of radar pixels. Existing deep learning models frequently generate over-smoothed predictions and excessive false alarms, especially at high rainfall thresholds. We propose Quantum Enhanced RainNet (QERainNet), a hybrid quantum-classical framework for pixel-level segmentation of hourly heavy rainfall events from radar sequences. Built on an EfficientNet-B4 encoder and a RainNet-style decoder, the framework introduces parameterized quantum circuits as lightweight feature-modulation operators. A quantum squeeze-and-excitation (QuantumSE) module is inserted into the encoder to recalibrate channel responses and strengthen convective-core-sensitive features, while a quantum bridge (QuantumBridge) module is placed at the bottleneck to enhance the separability of rare heavy rainfall patterns in high-level semantic space. Experiments on reprocessed radar precipitation data from the German Weather Service show that the proposed framework outperforms recurrent and transformer-based baselines across all evaluated thresholds. At the most challenging 1-hour accumulation threshold of $\tau=20~\mathrm{mm}$, QERainNet improves the Critical Success Index from 0.0567 to 0.0922 and reduces the False Alarm Ratio from 0.9368 to 0.8863 relative to Earthformer, indicating a better detection--false-alarm trade-off. Ablation results show that the two quantum modules play complementary roles in suppressing background-induced false alarms and enhancing event-sensitive semantics. End-to-end inference on the Tianyan-176 superconducting quantum computer system provides preliminary evidence that the proposed modulation mechanism can be executed on noisy intermediate-scale quantum hardware with nearly the same verification performance as in simulation.
\end{abstract}


\section{Introduction}
Heavy rainfall nowcasting is an important capability for urban flood warning, transportation scheduling, drainage control, and emergency response. Compared with general precipitation forecasting, the prediction of short-duration heavy rainfall is substantially more difficult because convective systems evolve rapidly, interact across scales, and exhibit strong spatial intermittency. Small spatial or temporal errors in the predicted location of convective cores can lead to substantial degradation in threshold-based warning skill~\citep{li2025review}.

Operational short-range precipitation forecasting still mainly relies on two technical routes. The first is numerical weather prediction, which describes atmospheric evolution from physical first principles. Although physically grounded, it is often limited by initialization errors, assimilation latency, and computational cost when the target is minute-scale or hour-scale warning of localized extremes~\citep{bauer2015quiet,leutbecher2008ensemble}. The second is radar-echo extrapolation based on Lagrangian advection. Such methods are efficient and remain widely used in practice, but they inherently assume quasi-stationary evolution and therefore struggle with convective initiation, rapid intensification, splitting, and dissipation~\citep{pulkkinen2019pysteps}.

Deep learning has provided a new route for data-driven precipitation nowcasting. Recurrent models such as ConvLSTM and TrajGRU demonstrated that spatiotemporal dependencies can be learned end-to-end from radar sequences~\citep{shi2015convolutional,shi2017deep}. More recent methods, including DGMR, NowcastNet, and diffusion-based models, have improved structural realism and uncertainty representation~\citep{ravuri2021skilful,zhang2023skilful,nai2024reliable,li2025extreme}. However, for warning-oriented heavy rainfall prediction, two difficulties remain particularly prominent. First, positive samples are extremely sparse at the pixel level, so optimization is dominated by non-event pixels. Second, regression-style learning and displacement-sensitive losses often encourage over-smoothed outputs, which can simultaneously suppress intense convective cores and enlarge weak precipitation regions. In practice, this leads to the familiar trade-off between missed detections and false alarms.

Quantum machine learning has recently attracted growing attention as a possible way to enhance nonlinear representation learning under limited parameter budgets. In the NISQ regime, the most practical route is not to replace the entire deep network with a quantum model, but to embed small parameterized quantum circuits (PQCs) into a classical architecture as trainable modules~\citep{biamonte2017quantum,benedetti2019parameterized,cerezo2021variational,tennie2023quantum}. This idea has already been explored in computer vision, time-series modeling, and remote sensing, where quantum circuits are typically used as compact nonlinear feature transformers or gating operators~\citep{henderson2020quanvolutional,chen2022quantum,ghosh2024hybrid}. Nevertheless, the application of hybrid quantum-classical modeling to heavy rainfall nowcasting remains largely unexplored, particularly for dense prediction under severe class imbalance and operational verification metrics.

This paper addresses that gap by proposing QERainNet, a hybrid quantum-classical framework for pixel-level segmentation of hourly heavy rainfall threshold events from radar data. Rather than using the quantum circuit as a standalone predictor, we use it as a structured feature-modulation operator within a scalable encoder--decoder architecture. The rationale is application-driven: the classical backbone preserves the strong spatial modeling capacity required for high-resolution precipitation fields, while the quantum branch is used selectively to strengthen event-sensitive channel interactions where rare heavy rainfall patterns are most likely to be diluted by background-dominated features.

The main contributions of this work are as follows:
\begin{itemize}
    \item We propose a hybrid quantum-classical framework named QERainNet for pixel-level threshold-event segmentation of 1-hour accumulated heavy rainfall. The framework embeds parameterized quantum circuits into a classical spatiotemporal encoder--decoder network as feature modulation modules, thereby improving nonlinear representation capability in a parameter-efficient manner and enhancing warning-oriented detection of rare heavy rainfall events without significantly increasing computational burden.

    \item We design two lightweight quantum modulation modules, namely QuantumSE and QuantumBridge, to enhance event-sensitive feature representation at different semantic levels of the network. QuantumSE recalibrates intermediate encoder features in a channel-wise manner to suppress background noise and strengthen convective-core responses. QuantumBridge introduces quantum-gated channel modulation at the bottleneck layer to enhance high-level semantic features related to heavy rainfall events and to reduce error diffusion during decoding.

    \item We conducted comprehensive experimental verification of QERainNet using real radar observation data and, for the first time, demonstrated its transferability to a real superconducting quantum computer system. Experiments demonstrate the strengths of QERainNet in detecting heavy rainfall events at a high accumulation threshold. At the most challenging 1-hour accumulation threshold of $20\,\mathrm{mm}$, QERainNet improves the Critical Success Index (CSI) by approximately $12.4\%$ relative to the classical backbone, while increasing the probability of detection and reducing the false alarm ratio. Ablation studies further reveal the complementary roles of the two quantum modules in improving prediction accuracy and controlling false alarms. Crucially, the successful deployment and consistency verification on the Tianyan-176 superconducting quantum chip system confirm the structural robustness and practical application potential of our proposed method on NISQ devices.
\end{itemize}

The remainder of this paper is organized as follows. Section~\ref{sec:related_work} reviews prior studies on heavy rainfall nowcasting and hybrid quantum-classical learning. Section~\ref{sec:data} describes the dataset, preprocessing pipeline, and evaluation metrics. Section~\ref{sec:method} presents QERainNet and its quantum modules. Section~\ref{sec:results} reports the experimental results. Finally, Section~\ref{sec:conclusion} concludes the paper and discusses its limitations.

\section{Related Work}
\label{sec:related_work}
Heavy rainfall nowcasting has evolved along three main lines: radar extrapolation, physics-based forecasting and blending, and deep learning. Radar-based extrapolation methods such as STEPS remain effective for very short lead times because they are computationally efficient and directly exploit recent radar observations, but their performance decreases rapidly when the evolution of convective systems departs from the advection assumption~\citep{bowler2006steps,germann2006predictability}. To extend lead time, extrapolation is often blended with numerical weather prediction. This improves physical consistency, yet systematic errors in intensity, timing, and localization remain difficult to remove completely~\citep{kober2012blending,sun2014use}. Statistical post-processing and ensemble calibration can further improve reliability, but these approaches generally operate after the forecasting stage rather than learning an end-to-end event representation~\citep{scheuerer2015statistical}.

Deep learning has substantially expanded the modeling space for precipitation nowcasting. Recurrent architectures, represented by ConvLSTM and its variants, learn spatiotemporal dependencies directly from observation sequences and have become standard baselines in radar nowcasting~\citep{shi2015convolutional}. Subsequent work explored stratified sampling, loss redesign, stochastic generation, and physics-aware modeling to improve performance on heavy precipitation and rare extremes~\citep{wang2024nowcasting,cao2025enhancing,ravuri2021skilful,zhang2023skilful}. Encoder--decoder architectures are particularly relevant to the present study because they preserve multi-scale spatial information through skip connections. RainNet showed that a U-Net-style structure can reconstruct radar precipitation fields effectively, but also highlighted the tendency toward spatial smoothing and peak underestimation~\citep{ayzel2020rainnet}. Later variants such as SmaAt-UNet, WU-Net, and RA-UNet improved efficiency or event sensitivity, yet the challenge of jointly preserving convective-core detail and suppressing false alarms remains unresolved~\citep{trebing2021smaat,chen2023improving,zhang2025deep}.

Quantum machine learning aims to exploit the structured nonlinear transformations available in quantum state space for representation learning and inference. In the current NISQ setting, the most realistic paradigm is the hybrid quantum-classical framework, in which a classical model performs large-scale feature extraction while parameterized quantum circuits are inserted into targeted modules that can benefit from higher-order feature interaction and compact trainable structure~\citep{biamonte2017quantum,cerezo2021variational,tennie2023quantum}. Representative studies have explored quantum convolution, quantum recurrent structures, and hybrid latent-space modeling for image and sequence tasks~\citep{cong2019quantum,jia2019quantum,chen2022quantum,henderson2020quanvolutional}. In remote sensing and dense prediction, recent work has further suggested that small quantum modules can act as latent feature transformers or context-enhancement operators without discarding the spatial modeling advantages of deep convolutional networks~\citep{ghosh2024hybrid}.

In meteorological and hydrological applications, however, existing quantum-enhanced models are still concentrated on low-dimensional or station-level prediction tasks, such as irradiance, wind, hydrological sequences, or generic environmental time series~\citep{dong2025bayesian,saberian2025hydroquantum,da2026exploring}. Research specifically targeting pixel-level heavy rainfall nowcasting remains very limited. This leaves three open issues. First, scalable architectural integration for two-dimensional precipitation fields is still underdeveloped. Second, there is insufficient validation under operational event-based metrics such as Critical Success Index, Probability of Detection, and False Alarm Ratio. Third, the functional role of the quantum component is often not clearly isolated, making it difficult to interpret whether any gain arises from useful nonlinear modulation or from incidental architectural changes.

Motivated by these gaps, this paper develops a hybrid quantum-classical framework in which quantum circuits are used as explicit feature-modulation operators inside a RainNet-style encoder--decoder. This design choice keeps the engineering backbone intact, while allowing the quantum branch to focus on the part of the problem where rare-event discrimination is most fragile: channel selection and semantic enhancement under severe imbalance.

\section{Data and Evaluation Metrics}
\label{sec:data}
\subsection{Data Source}
We use the German Weather Service (Deutscher Wetterdienst, DWD) {RADKLIM} {YW} product, version 2017.002~\citep{winterrath2018radklim}. This product provides reprocessed, quasi-gauge-adjusted radar precipitation fields at 5-min intervals on a $1\times1\,\mathrm{km}^2$ polar stereographic grid. We read the \texttt{RR} variable from the daily NetCDF files. It stores the precipitation amount for each 5-min interval in $\mathrm{kg\,m^{-2}}$, numerically equivalent to millimetres of water. We sum 12 consecutive 5-min amounts to obtain the 1-h accumulation used for the event labels.

To focus on the most active convective season and increase the frequency of intense events, we use the June--August (JJA) periods of 2022--2024. For computational feasibility and to enrich the proportion of heavy rainfall samples, we extract a representative sub-region in southern Germany, approximately spanning $47.4^\circ\mathrm{N}$--$48.5^\circ\mathrm{N}$ and $10.1^\circ\mathrm{E}$--$11.9^\circ\mathrm{E}$, covering parts of Upper Bavaria and Allg{\"a}u. This region is meteorologically meaningful because it is influenced by Alpine orographic lifting and exhibits a relatively high density of short-duration summer heavy rainfall events.

\begin{table}[h]
\centering
\caption{Distribution of nonoverlapping 1-hour accumulated precipitation in the study area during June--August 2022--2024}
\label{tab:bin_dist_all}
\resizebox{0.75\columnwidth}{!}{%
\begin{tabular}{lrr}
\toprule
1-hour accumulation (mm) & Valid pixel-hours & Percentage (\%) \\
\midrule
$[0,0.1)$ & 96\,170\,259 & 88.6683 \\
$[0.1,5)$ & 11\,422\,110 & 10.5311 \\
$[5,10)$ & 720\,840 & 0.6646 \\
$[10,15)$ & 101\,440 & 0.0935 \\
$[15,20)$ & 28\,257 & 0.0261 \\
$[20,\infty)$ & 17\,834 & 0.0164 \\
\midrule
Total & 108\,460\,740 & 100.0000 \\
\bottomrule
\end{tabular}%
}
\par\smallskip
\begin{minipage}{0.95\linewidth}
\normalsize
Note: Statistics cover all 276 days in June--August 2022--2024 on the final $128\times128$ grid used by the models. Within each daily file, consecutive 5-min precipitation amounts are grouped into nonoverlapping blocks of 12 frames, beginning with the first frame. A pixel-hour is excluded if any constituent observation is invalid. Of the 108,527,616 possible pixel-hours, 66,876 are excluded, leaving 108,460,740 valid pixel-hours. Bins are left-closed and right-open.
\end{minipage}
\end{table}

Table~\ref{tab:bin_dist_all} shows a pronounced long-tailed distribution of hourly accumulated precipitation in the study area. Approximately $88.67\%$ of valid pixel-hours have accumulations below $0.1\,\mathrm{mm}$, whereas only $0.0164\%$ reach or exceed $20\,\mathrm{mm}$. This scarcity of high-threshold heavy rainfall events at the pixel level motivates the threshold-event formulation and the use of event-based verification metrics, including CSI, Probability of Detection (POD), and False Alarm Ratio (FAR). The table counts observations in nonoverlapping hourly accumulation fields and should be distinguished from target-pixel occurrences in overlapping sliding windows, which repeatedly count observations shared by adjacent target periods.

\subsection{Data Preprocessing}
\label{subsec:data_preprocessing}
To convert the original radar sequence into a learning-ready dataset, we construct a preprocessing pipeline that includes spatial cropping, quality control, sliding-window sampling, and event-label generation.

We first crop the full RADOLAN grid to the target sub-region and then center-crop the resulting $134\times146$ field to a fixed $128\times128$ window, using zero-based, end-exclusive row indices $[3,131)$ and column indices $[9,137)$. This preserves the main high-risk area while standardizing input dimensions across all models. When constructing model inputs and supervision targets, missing values (\texttt{FillValue}=999), negative values, and non-finite values are treated as invalid pixels and replaced with $0.0\,\mathrm{mm}$ before the logarithmic transformation. For the observational distribution in Table~\ref{tab:bin_dist_all}, however, pixel-hours containing any invalid constituent observation are excluded to prevent missing observations from being counted as dry or low-precipitation conditions.

Before generating samples, we sort the available dates chronologically and partition them into training, validation, and test subsets with an approximate date-count ratio of $70\%:15\%:15\%$. The training set comprises June--August of 2022 and 2023 and June 1--9, 2024 (193 days; 51,145 samples). The validation set covers June 10--July 20, 2024 (41 days; 10,865 samples), and the test set covers July 21--August 31, 2024 (42 days; 11,130 samples). We then apply a dense sliding window separately within each daily file in each subset. Each sample contains 24 consecutive frames: the first 12 frames ($1$ hour) are used as input and the last 12 frames ($1$ hour) are used to construct the target. The window stride is one frame ($5$ minutes). Windows do not cross daily file boundaries, and the subsets do not share source frames.

At the most challenging event threshold, $\tau=20\,\mathrm{mm}$, the training, validation, and test sets contain 2,264, 624, and 792 windows with at least one positive target pixel, spanning 59, 17, and 21 dates, respectively. The test set contains 54,785 positive target pixel occurrences at this threshold, counted over all overlapping target windows. Thus, high-threshold events in the test set occur across multiple dates. Because adjacent windows overlap in time, neither window counts nor counts of event-containing dates represent numbers of independent meteorological episodes.

To reduce the dynamic range of precipitation and improve optimization stability, the 5-min precipitation amount $R$ is transformed into the logarithmic domain:
\begin{equation}
\mathbf{X}=\ln(1+R).
\end{equation}

The target of the model is not the raw future rainfall sequence, but a binary threshold-event field derived from the next hour of accumulated precipitation. Let $X^{\mathrm{out}}_t(x,y)$ denote the log-transformed precipitation at spatial location $(x,y)$ for the $t$-th future frame. The corresponding 1-hour accumulated precipitation is computed as
\begin{equation}
R_{1h}(x,y)=\sum_{t=1}^{12}\left[\exp\!\big(X^{\mathrm{out}}_t(x,y)\big)-1\right],
\end{equation}
and the event label under threshold $\tau$ is defined by
\begin{equation}
E^{(\tau)}(x,y)=\mathbb{I}\left(R_{1h}(x,y)\ge \tau\right).
\end{equation}
At inference time, the model outputs a logit field $\hat{Z}(x,y)$, which is converted into an event probability
\begin{equation}
\hat{P}(x,y)=\sigma\!\left(\hat{Z}(x,y)\right),
\end{equation}
and then binarized with probability threshold $p_{\mathrm{thr}}$:
\begin{equation}
\hat{E}^{(p_{\mathrm{thr}})}(x,y)=\mathbb{I}\left(\hat{P}(x,y)\ge p_{\mathrm{thr}}\right).
\end{equation}

\subsection{Evaluation Metrics}
\label{sec:metric}
Because hourly heavy rainfall events are extremely rare at the pixel level, evaluation metrics dominated by true negatives are not sufficiently informative. We therefore adopt the standard contingency-table-based event verification framework. After aggregating all spatial and temporal predictions in the test set, we compute hits ($TP$), misses ($FN$), false alarms ($FP$), and correct negatives ($TN$):
\begin{equation}
\left\{
\begin{aligned}
TP &= \sum \mathbb{I}\!\left(\hat{E}=1 \wedge E=1\right),\\
FN &= \sum \mathbb{I}\!\left(\hat{E}=0 \wedge E=1\right),\\
FP &= \sum \mathbb{I}\!\left(\hat{E}=1 \wedge E=0\right),\\
TN &= \sum \mathbb{I}\!\left(\hat{E}=0 \wedge E=0\right).
\end{aligned}
\right.
\end{equation}

Based on this contingency table, we compute POD, FAR, and CSI as follows:
\begin{equation}
\mathrm{POD}=\frac{TP}{TP+FN},
\end{equation}
\begin{equation}
\mathrm{FAR}=\frac{FP}{TP+FP},
\end{equation}
\begin{equation}
\mathrm{CSI}=\frac{TP}{TP+FN+FP}.
\end{equation}
CSI is used as the primary ranking metric because it ignores $TN$ and is therefore better suited to rare-event verification. POD and FAR are reported alongside CSI to expose the balance between missed detections and false alarms. For each rainfall threshold $\tau$, all metrics are computed after aggregating the contingency table over the full test set. Case-level metrics are computed from the contingency counts of each individual sample. Ratios with a zero denominator are reported as N/A.

\section{Method}
\label{sec:method}

\subsection{Problem Formulation and Learning Objective}
\label{sec:method_problem}
We formulate heavy rainfall nowcasting as a pixel-level segmentation problem for hourly threshold events. Given a radar quantitative precipitation estimation sequence with temporal resolution of $5$ minutes, the model takes the previous hour of log-domain precipitation fields ($T_{\mathrm{in}}=12$ frames) as input and outputs a probability map indicating whether the accumulated precipitation over the next hour reaches a predefined threshold.

Let the input sequence be $\mathbf{X}_{1:T_{\mathrm{in}}}$. The model learns the mapping
\begin{equation}
\hat{\mathbf{Z}} = f_{\Theta}\!\left(\mathbf{X}_{1:T_{\mathrm{in}}}\right),\qquad 
\hat{\mathbf{P}}=\sigma(\hat{\mathbf{Z}}),
\end{equation}
where $\hat{\mathbf{Z}}$ denotes the output logits, $\hat{\mathbf{P}}$ the event probabilities, and $\Theta$ the learnable parameters. The supervision label is the binary event field $E^{(\tau)}$ constructed from the accumulated precipitation over the next $T_{\mathrm{out}}=12$ frames under threshold $\tau$. The full model is trained end-to-end to minimize pixel-level classification error in the presence of severe class imbalance.

\subsection{Overall Model Architecture}
\label{sec:method_overall}
\begin{figure*}[!t]
  \centering
  \includegraphics[width=1\linewidth]{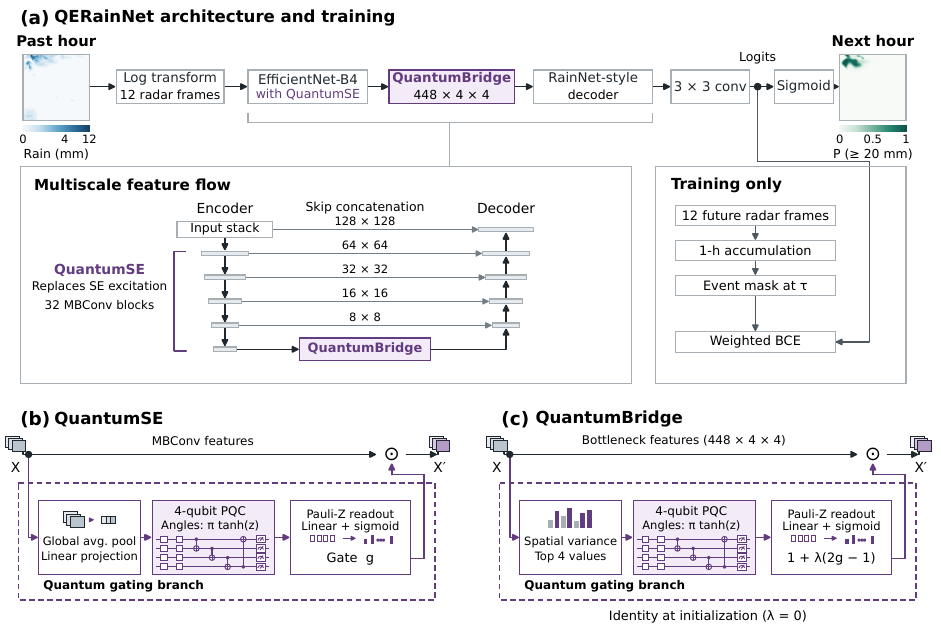}
  \caption{Forecast and training pathways of QERainNet. (a) The upper row traces the forward pass from radar observations to pixelwise event probabilities. The two insets show the multiscale skip connections and the construction of the binary supervision mask. The maps show the latest observed 5-min accumulation and the estimated probability of next-hour accumulation reaching $20\,\mathrm{mm}$ for the same test example, with the quantum circuits evaluated in simulation. (b) QuantumSE generates channel weights from pooled features through a learned projection and quantum readout. (c) QuantumBridge generates residual channel scales from the four largest spatial variance values. The learnable scalar $\lambda$ is initialized to zero, giving the identity mapping at initialization. The two modules use independently parameterized instances of the circuit design in Figure~\ref{fig:pqc}.}
  \label{fig:flowerchar}
\end{figure*}

Figure~\ref{fig:flowerchar}(a) summarizes the forecast and training pathways of QERainNet. The model stacks the 12 log-transformed radar precipitation fields from the previous hour along the channel dimension. The EfficientNet-B4 encoder extracts multiscale features, and the RainNet-style decoder progressively upsamples the bottleneck representation, concatenating four encoder features and the input stack at the corresponding resolutions. A $3\times3$ convolution produces pixelwise logits, and a sigmoid maps them to estimated probabilities of next-hour accumulation reaching $\tau$. During training, the observed next-hour accumulation is thresholded at $\tau$ to form a binary event mask. The mask and the predicted logits are the two inputs to the positive-class-weighted binary cross-entropy loss.

The two quantum modules act at different points in this pathway. QuantumSE replaces the excitation branch of the squeeze-and-excitation (SE) module in each of the 32 MBConv blocks, retaining global average pooling and channel-wise reweighting (Figure~\ref{fig:flowerchar}(b)). QuantumBridge operates on the deepest feature map. It uses the four largest channel-wise spatial variance values to construct its circuit input and applies residual scaling to all bottleneck channels (Figure~\ref{fig:flowerchar}(c)).

\subsection{Backbone Network}
\label{sec:method_backbone}
RainNet-style models use a fully convolutional encoder--decoder to capture the spatiotemporal morphology of precipitation fields. The encoder progressively enlarges the receptive field and extracts features ranging from local textures to mesoscale organization, whereas the decoder restores spatial resolution and fuses shallow and deep representations through skip connections.

We adopt the U-Net-style decoding strategy of RainNet and use EfficientNet-B4~\citep{tan2019efficientnet} as the encoder. We refer to this combination as the classical backbone throughout the experiments, distinguishing it from the original RainNet architecture. The classical backbone is labeled ``RainNet'' in the tables and qualitative visualizations and ``Classical backbone'' in Figure~\ref{fig:perf_diagram}. Each of the encoder's 32 MBConv blocks contains a classical SE module for channel recalibration. In QERainNet, QuantumSE replaces the excitation branches of all 32 SE modules while retaining global average pooling and channel-wise feature reweighting. The 32 classical SE excitation branches contain 3,146,448 parameters in total, whereas their QuantumSE replacements contain 251,032, a reduction of 2,895,416 parameters. This difference accounts for the change in model size between the classical backbone and the QuantumSE-only variant in Table~\ref{tab:ablation}.

Let $\{F^{(l)}\}_{l=0}^{L}$ denote the features at successive resolutions, with $F^{(0)}$ the input stack and $F^{(L)}$ the deepest encoder feature. The decoder computes
\begin{equation}
\hat{\mathbf{Z}}
=\mathrm{Head}\!\left(\mathrm{Dec}\bigl(\mathrm{Bridge}(F^{(L)}),\, \{F^{(l)}\}_{l<L}\bigr)\right).
\end{equation}
Here, $\mathrm{Bridge}(\cdot)$ denotes the transformation applied to the bottleneck, which may be an identity mapping, a classical bridge, or the proposed quantum bridge. The decoder $\mathrm{Dec}(\cdot)$ performs progressive upsampling and skip fusion, and $\mathrm{Head}(\cdot)$ maps the final feature tensor to pixel-level logits through a $3\times3$ convolution.

\subsection{Quantum Feature Modulation}
\label{sec:method_pqc}
\begin{figure}[h]
  \centering
  \includegraphics[width=0.60\linewidth]{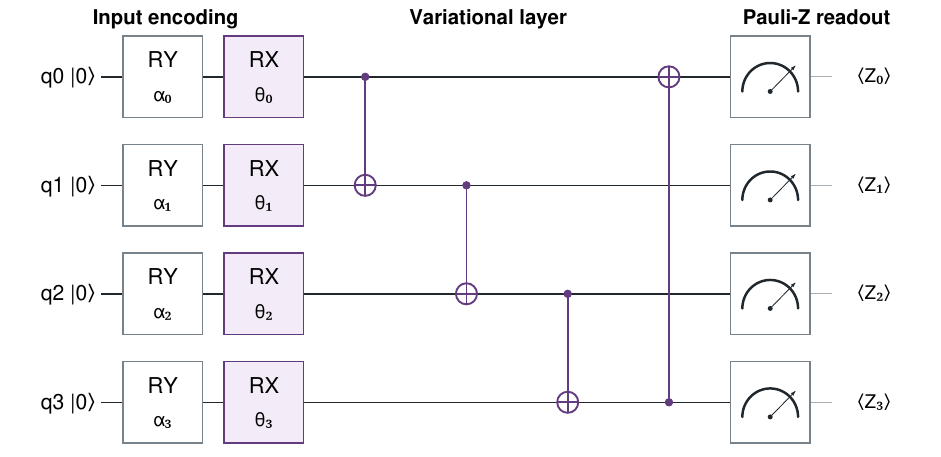}
  \caption{Parameterized quantum circuit used by QuantumSE and QuantumBridge in the experiments ($n=4$, $L_q=1$). The wires are numbered from zero. The labels $\theta_i$ denote the trainable angles $\theta_{1,i}$ in the single variational layer. Filled dots and circled plus signs identify the control and target qubits of each CNOT, respectively. The four readout values are the Pauli-$Z$ expectations $q_i=\langle Z_i\rangle$.}
  \label{fig:pqc}
\end{figure}

In QERainNet, the PQC is not used as an independent predictor. Instead, it serves as a compact nonlinear generator of channel-wise modulation signals. Given an input angle vector $\boldsymbol{\alpha}\in\mathbb{R}^{n}$, the circuit state is
\begin{equation}
\ket{\psi(\boldsymbol{\alpha};\boldsymbol{\theta})}
=
U(\boldsymbol{\theta})\,U_{\mathrm{enc}}(\boldsymbol{\alpha})\,\ket{0}^{\otimes n},
\end{equation}
where $n$ is the number of qubits. Figure~\ref{fig:pqc} shows the four-qubit, single-layer circuit used in the experiments, implemented with the Cqlib SDK~\citep{tianyan2026cqlib}. Each qubit starts in $\ket{0}$ and receives an input rotation $R_y(\alpha_i)$ followed by a trainable rotation $R_x(\theta_{1,i})$. The four CNOT gates are then applied in the order $0\to1$, $1\to2$, $2\to3$, and $3\to0$, with each arrow pointing from the control to the target qubit. In the general formulation, the $R_x$ rotations and the CNOT ring form a variational layer indexed by $\ell=1,\ldots,L_q$.

For the single-layer configuration used here, each circuit contains four trainable $R_x$ rotation angles. The 32 QuantumSE modules have independent circuit parameters, contributing 128 angles, and QuantumBridge contributes four additional angles. The complete QERainNet therefore contains 132 trainable circuit angles across 33 circuit instances; this count excludes the surrounding classical projection layers.

The circuit is measured in the computational basis. For qubit $i$, the Pauli-$Z$ expectation is $q_i=P_i(0)-P_i(1)$, where $P_i(b)$ is the marginal probability of outcome $b\in\{0,1\}$. The circuit readout is denoted by $\mathbf{q}=[q_0,\ldots,q_{n-1}]^\top\in\mathbb{R}^n$. Each module projects this readout vector into channel space to compute its gating coefficients.

\subsection{QuantumSE}
\label{sec:method_qse}
Heavy rainfall segmentation is dominated by background pixels, so useful convective information is often concentrated in only a subset of channels. Classical squeeze-and-excitation modules learn channel weights through a small multilayer perceptron~\citep{hu2018squeeze}, but in strongly imbalanced settings the learned gating may degenerate toward weak or near-identity modulation. To address this, we construct QuantumSE by retaining the global-average-pooling squeeze operation and channel-wise feature reweighting of classical SE, and replacing its excitation branch with an input projection, a parameterized quantum circuit, and an output projection. This replacement is applied to all 32 SE modules in the encoder.

Given an intermediate feature tensor $X\in\mathbb{R}^{B\times C\times H\times W}$, we first obtain a channel descriptor through global average pooling:
\begin{equation}
\mathbf{s}=\mathrm{GAP}(X)\in\mathbb{R}^{B\times C}.
\end{equation}
A linear layer with bias projects this descriptor to the qubit dimension:
\begin{equation}
\mathbf{z}=\mathbf{s}W_{\mathrm{in}}^{\top}+\mathbf{b}_{\mathrm{in}}\in\mathbb{R}^{B\times n}.
\end{equation}
To keep the encoded angles bounded and stabilize optimization, we apply
\begin{equation}
\boldsymbol{\alpha}=\pi\,\tanh(\mathbf{z})\in\mathbb{R}^{B\times n}.
\end{equation}
The PQC produces a quantum feature vector $\mathbf{q}\in\mathbb{R}^{B\times n}$, which is mapped back to channel space through an output projection with bias and a sigmoid activation to obtain a gating vector:
\begin{equation}
\mathbf{g}=\sigma\!\left(\mathbf{q}W_{\mathrm{out}}^{\top}+\mathbf{b}_{\mathrm{out}}\right)\in(0,1)^{B\times C}.
\end{equation}
Here, $W_{\mathrm{in}}\in\mathbb{R}^{n\times C}$ and $W_{\mathrm{out}}\in\mathbb{R}^{C\times n}$ are the projection matrices. The biases $\mathbf{b}_{\mathrm{in}}\in\mathbb{R}^{n}$ and $\mathbf{b}_{\mathrm{out}}\in\mathbb{R}^{C}$ are broadcast across the batch dimension, and the channel weights are broadcast across the spatial dimensions. The recalibrated feature map is then
\begin{equation}
X' = X \odot \mathbf{g}.
\end{equation}

The role of QuantumSE is therefore not merely architectural substitution. By using a trainable quantum circuit as the excitation generator, the module introduces a structured nonlinear mapping with explicit cross-qubit interaction, which in turn yields channel gating that is more sensitive to rare convective patterns than a purely classical excitation branch.

\subsection{QuantumBridge}
\label{sec:method_qbridge}
The bottleneck feature $F^{(L)}$ aggregates the largest receptive field and the highest semantic abstraction in the network. In the heavy rainfall setting, however, this is also the stage where rare-event signatures are most easily diluted by the overwhelming number of non-event pixels. We therefore introduce QuantumBridge to inject event-sensitive selectivity into the bottleneck representation before decoding.

For a bottleneck feature tensor $X\in\mathbb{R}^{B\times C\times h\times w}$, we use spatial variance as a simple channel-activity descriptor:
\begin{equation}
\mathbf{v}=\mathrm{Var}_{(h,w)}(X)\in\mathbb{R}^{B\times C}.
\end{equation}
Channels with higher spatial variance are more likely to encode localized enhancement and structural heterogeneity associated with convective cores. We therefore select the Top-$k$ active channels with $k=n$ and use them as the quantum input:
\begin{equation}
\mathbf{z}=\mathrm{TopK}(\mathbf{v},n)\in\mathbb{R}^{B\times n},
\qquad
\boldsymbol{\alpha}=\pi\,\tanh(\mathbf{z}).
\end{equation}
Compared with a learnable dimensionality-reduction layer, this strategy introduces almost no extra parameters and explicitly biases the quantum branch toward event-sensitive channels.

The PQC output $\mathbf{q}\in\mathbb{R}^{B\times n}$ is then mapped to a full channel gate through a linear projection with bias:
\begin{equation}
\mathbf{g}=\sigma\!\left(\mathbf{q}W_{\mathrm{gate}}^{\top}+\mathbf{b}_{\mathrm{gate}}\right)\in(0,1)^{B\times C}.
\end{equation}
Here, $W_{\mathrm{gate}}\in\mathbb{R}^{C\times n}$ is the projection matrix and $\mathbf{b}_{\mathrm{gate}}\in\mathbb{R}^{C}$ is the bias vector. To avoid unstable perturbation of the backbone in early training, we modulate the bottleneck through a learnable symmetric scaling factor:
\begin{equation}
\mathrm{scale}=1+\lambda(2\mathbf{g}-1),
\end{equation}
\begin{equation}
X' = X \odot \mathrm{scale}.
\end{equation}
Here, $\lambda$ is a learnable scalar initialized to zero, so the bridge is an identity mapping at initialization. This preserves the incoming features at the start of training. Subsequently, $\lambda$ is optimized jointly with the other model parameters to control the strength and sign of the modulation.

Placing QuantumBridge at the bottleneck is motivated by the observation that threshold-event recognition depends primarily on mesoscale organization and globally aggregated convective semantics rather than on shallow texture alone. Enhancing these semantics before decoding helps reduce boundary over-expansion and suppress false-alarm diffusion in the final prediction map.

\section{Experiments}
\label{sec:results}

\subsection{Experimental Setup}
\label{subsec:compare_setup}
We evaluate QERainNet on the JJA data from 2022 to 2024 using the protocol described above. The comparison includes ConvLSTM, PredRNNv2~\citep{wang2022predrnn}, Earthformer~\citep{gao2022earthformer}, and the classical backbone defined in Section~\ref{sec:method_backbone}. These models provide complementary reference points: the recurrent architectures capture spatiotemporal dependencies, Earthformer uses Transformer-based modeling, and the classical backbone enables comparison within the same encoder--decoder architecture. For event segmentation, each baseline takes the preceding 12 radar frames and outputs a single-channel event-logit map. ConvLSTM and PredRNNv2 map their final-time hidden features through convolutional output heads, whereas Earthformer uses a single-time-step, single-channel target field. All baselines are trained directly against the binary labels constructed from the following hour of accumulated precipitation using the same positive-class-weighted binary cross-entropy loss.

Unless otherwise stated, the quantum modules use $n_q=4$ qubits and an ansatz depth of $L_q=1$. All models share the same preprocessing pipeline, input--output setting, and evaluation protocol. To address the sparsity of positive event labels, training uses a positive-class-weighted binary cross-entropy loss, averaged over all spatial pixels in the batch:
\begin{equation}
\mathcal{L}_{\mathrm{BCE}}=
-\frac{1}{BHW}\sum_{b=1}^{B}\sum_{i=1}^{H}\sum_{j=1}^{W}
\left[
 w^{+}E_{bij}\log\sigma(\hat{Z}_{bij})
 +(1-E_{bij})\log\!\left(1-\sigma(\hat{Z}_{bij})\right)
\right],
\end{equation}
where $B$ is the batch size, $H$ and $W$ are the spatial dimensions, $E_{bij}$ is the binary event label, and $\hat{Z}_{bij}$ is the predicted logit. The positive-class weight is set to $w^{+}=100$. We implement this loss using \texttt{BCEWithLogitsLoss}, which takes logits directly for numerical stability. The training batch size is set to 64 for QERainNet, the classical backbone, ConvLSTM, and PredRNNv2, and to 8 for Earthformer. Optimization is performed with Adam using a base learning rate of $\eta=3\times10^{-4}$, zero weight decay, and $30$ epochs. The learning rate follows a linear warm-up for the first two epochs and cosine annealing thereafter, with minimum learning rate $\eta_{\min}=3\times10^{-6}$.

The training implementation selects the checkpoint with the lowest validation loss for test evaluation. During inference, the event probability map is binarized with $p_{\mathrm{thr}}=0.5$ unless threshold scanning is explicitly discussed. The main evaluation thresholds are $\tau\in\{10,15,20\}\,\mathrm{mm}$ for 1-hour accumulated precipitation.

\subsection{Simulation Results}
\label{subsec:compare}
\subsubsection{Quantitative Results for Different Rainfall Thresholds}
\label{subsec:compare_metrics}
Table~\ref{tab:compare} presents the main quantitative results at three rainfall thresholds. QERainNet achieves higher CSI and lower FAR than the recurrent and Transformer-based baselines at all evaluated thresholds. Relative to Earthformer, CSI improves by approximately $9.2\%$, $27.5\%$, and $62.6\%$ at thresholds of 10, 15, and 20 mm, respectively. At the most challenging threshold, $\tau=20\,\mathrm{mm}$, QERainNet achieves the highest CSI and the lowest FAR among all methods listed in the table. Compared with the classical backbone, CSI increases from 0.0820 to 0.0922, a relative improvement of approximately $12.4\%$; POD increases from 0.3084 to 0.3276; and FAR decreases from 0.8996 to 0.8863. These joint improvements indicate a more favorable balance between event detection and false-alarm control under this high-threshold setting.

PredRNNv2 attains the highest POD at all thresholds, but its high FAR limits CSI. At the higher rainfall thresholds, both ConvLSTM and PredRNNv2 achieve lower CSI than Earthformer and QERainNet. The classical backbone provides a direct reference for assessing the gains associated with the quantum modules. Although the performance differences between QERainNet and the classical backbone vary with the rainfall threshold, the simultaneous improvements in CSI, POD, and FAR at 20 mm support more effective discrimination of rare heavy rainfall events, beyond a simple increase in positive prediction frequency.

\begin{table}[h]
  \centering
  \caption{Comparison of event-segmentation results under different 1-hour accumulated precipitation thresholds.}
  \label{tab:compare}
  \begin{adjustbox}{width=0.7\textwidth}
  \begin{tabular}{c l c c c}
    \toprule
    Threshold (mm) & Method & CSI$\uparrow$ & POD$\uparrow$ & FAR$\downarrow$ \\
    \midrule
    \multirow{5}{*}{10}
      & PredRNNv2 & 0.0687 & $\bm{0.7401}$ & 0.9296 \\
      & ConvLSTM  & 0.0627 & 0.6268 & 0.9349 \\
      & Earthformer & 0.1490 & 0.5406 & 0.8294 \\
      & RainNet & 0.1619 & 0.5615 & 0.8146 \\
      & QERainNet & $\bm{0.1627}$ & 0.5603 & $\bm{0.8135}$ \\
    \midrule
    \multirow{5}{*}{15}
      & PredRNNv2 & 0.0582 & $\bm{0.5797}$ & 0.9392 \\
      & ConvLSTM  & 0.0515 & 0.4698 & 0.9453 \\
      & Earthformer & 0.1000 & 0.3623 & 0.8786 \\
      & RainNet & $\bm{0.1291}$ & 0.3586 & $\bm{0.8322}$ \\
      & QERainNet & 0.1275 & 0.3956 & 0.8416 \\
    \midrule
    \multirow{5}{*}{20}
      & PredRNNv2 & 0.0411 & $\bm{0.4254}$ & 0.9565 \\
      & ConvLSTM  & 0.0424 & 0.3237 & 0.9535 \\
      & Earthformer & 0.0567 & 0.3554 & 0.9368 \\
      & RainNet & 0.0820 & 0.3084 & 0.8996 \\
      & QERainNet & $\bm{0.0922}$ & 0.3276 & $\bm{0.8863}$ \\
    \bottomrule
  \end{tabular}
  \end{adjustbox}
\end{table}

\subsubsection{Trigger Threshold Analysis}
\label{subsec:perfdiag}
\begin{figure*}[t]
  \centering
  \includegraphics[width=1\linewidth]{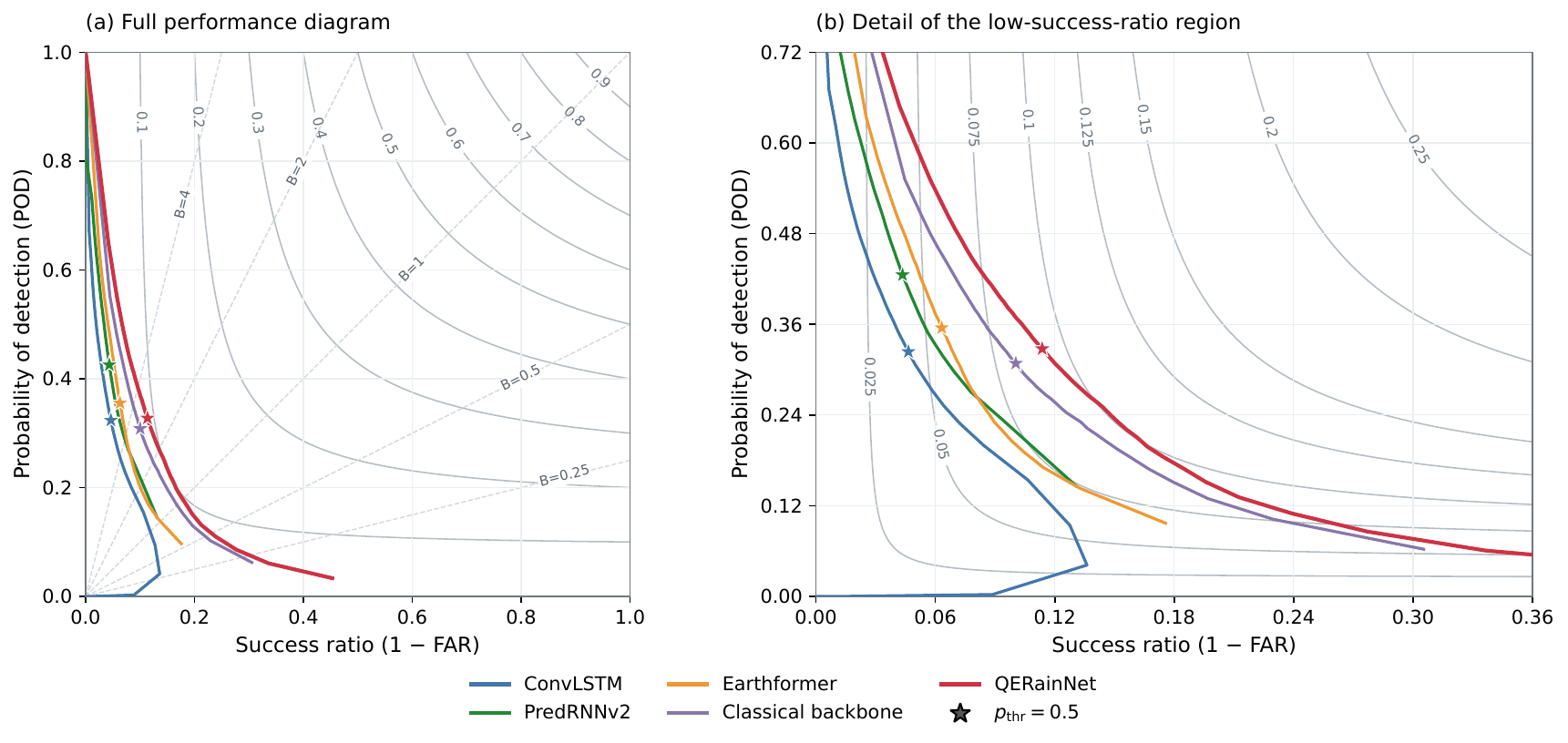}
  \caption{Performance diagrams for probability-threshold scanning of 1-hour accumulated rainfall events at $\tau=20\,\mathrm{mm}$. (a) Full performance diagram. (b) Detail of the low-success-ratio region. The horizontal and vertical axes show SR and POD, respectively. Colored curves trace the operating points of each model, and stars mark $p_{\mathrm{thr}}=0.5$. Gray solid lines indicate CSI contours, and gray dashed lines indicate frequency bias, $B=\mathrm{POD}/SR$. ``Classical backbone'' corresponds to RainNet in the tables. Operating points with no positive predictions are omitted because SR is undefined.}
  \label{fig:perf_diagram}
\end{figure*}

To complement the fixed-decision-threshold results, Figure~\ref{fig:perf_diagram} presents performance diagrams obtained by varying the probability threshold. The rainfall-event threshold is fixed at $\tau=20\,\mathrm{mm}$, while the probability decision threshold $p_{\mathrm{thr}}$ is varied from 0 to 1 in increments of 0.02. At each decision threshold, TP, FP, and FN are aggregated over the evaluation samples before POD, FAR, and CSI are calculated. The horizontal axis shows the success ratio (SR), defined as $SR=1-\mathrm{FAR}$, and the vertical axis shows POD. Valid operating points are connected in ascending order of the decision threshold. When no positive predictions are produced, SR is undefined because its denominator is zero, and the corresponding operating point is omitted. Figure~\ref{fig:perf_diagram}(a) shows the full coordinate range, while Figure~\ref{fig:perf_diagram}(b) provides a closer view of the low-SR region. Stars mark the operating points at $p_{\mathrm{thr}}=0.5$, as reported in Table~\ref{tab:compare}. The CSI contours are calculated as
\begin{equation}
\label{eq:csi_pod_sr}
\mathrm{CSI}
=\frac{1}{\frac{1}{\mathrm{POD}}+\frac{1}{SR}-1}.
\end{equation}
Curves closer to the upper-right corner therefore indicate a better detection--false-alarm trade-off.

The main operating regions of all models are concentrated at relatively low SR, reflecting the difficulty of controlling false alarms for rare heavy-rainfall events. The enlarged view further illustrates the trade-off between detection probability and success ratio. Over portions of the common POD range, the QERainNet curve lies to the right of the other model curves, indicating a higher success ratio at comparable detection probability. The classical backbone also exhibits competitive performance, providing a more direct reference for assessing the gains associated with the quantum modules.

At $p_{\mathrm{thr}}=0.5$, QERainNet achieves a CSI of 0.0922, compared with 0.0820 for the classical backbone and 0.0567 for Earthformer. Relative to Earthformer, QERainNet has a slightly lower POD but a lower FAR, yielding a higher CSI. Its improvement at this operating point therefore reflects a better balance between detection and false-alarm control, rather than simultaneous improvements in every metric.

This supports the interpretation that the proposed quantum modules improve structural selectivity rather than merely shifting the classifier toward aggressive activation.

The threshold-scan analysis is therefore consistent with the fixed operating-point results in Table~\ref{tab:compare}: QERainNet provides the most robust compromise between event detection and false-alarm control under the most difficult high-threshold setting.

\begin{table}[h]
\centering
\caption{Typical sample-level evaluation results for no-event and event cases. Metrics are computed from the pixel-level contingency counts of each case; ratios with a zero denominator are reported as N/A.}
\label{tab:case_metrics}
\begin{adjustbox}{width=0.6\textwidth}
\begin{tabular}{c l c c c}
\toprule
Sample & Method & CSI$\uparrow$ & POD$\uparrow$ & FAR$\downarrow$ \\
\midrule
\multirow{5}{*}{No-event 1}
& ConvLSTM & 0.0000 & N/A & 1.0000 \\
& PredRNNv2 & 0.0000 & N/A & 1.0000 \\
& Earthformer & 0.0000 & N/A & 1.0000 \\
& RainNet & 0.0000 & N/A & 1.0000 \\
& QERainNet & N/A & N/A & N/A \\
\midrule
\multirow{5}{*}{No-event 2}
& ConvLSTM & 0.0000 & N/A & 1.0000 \\
& PredRNNv2 & 0.0000 & N/A & 1.0000 \\
& Earthformer & 0.0000 & N/A & 1.0000 \\
& RainNet & 0.0000 & N/A & 1.0000 \\
& QERainNet & 0.0000 & N/A & 1.0000 \\
\midrule
\multirow{5}{*}{Event 1}
& ConvLSTM & 0.2680 & 0.4647 & 0.6123 \\
& PredRNNv2 & 0.2732 & 0.5385 & 0.6433 \\
& Earthformer & 0.2228 & $\bm{0.8077}$ & 0.7647 \\
& RainNet & 0.2582 & 0.5769 & 0.6814 \\
& QERainNet & $\bm{0.3357}$ & 0.5994 & $\bm{0.5671}$ \\
\midrule
\multirow{5}{*}{Event 2}
& ConvLSTM & 0.1407 & 0.4928 & 0.8354 \\
& PredRNNv2 & 0.1657 & 0.6928 & 0.8211 \\
& Earthformer & 0.2478 & $\bm{0.8058}$ & 0.7365 \\
& RainNet & 0.2496 & 0.4957 & 0.6654 \\
& QERainNet & $\bm{0.3274}$ & 0.5855 & $\bm{0.5738}$ \\
\bottomrule
\end{tabular}
\end{adjustbox}
\end{table}

\subsubsection{Qualitative Analysis}
\label{subsec:qualitative}
\begin{figure*}[p]
\centering
\begin{subfigure}[t]{0.975\textwidth}
\centering
\includegraphics[width=\textwidth]{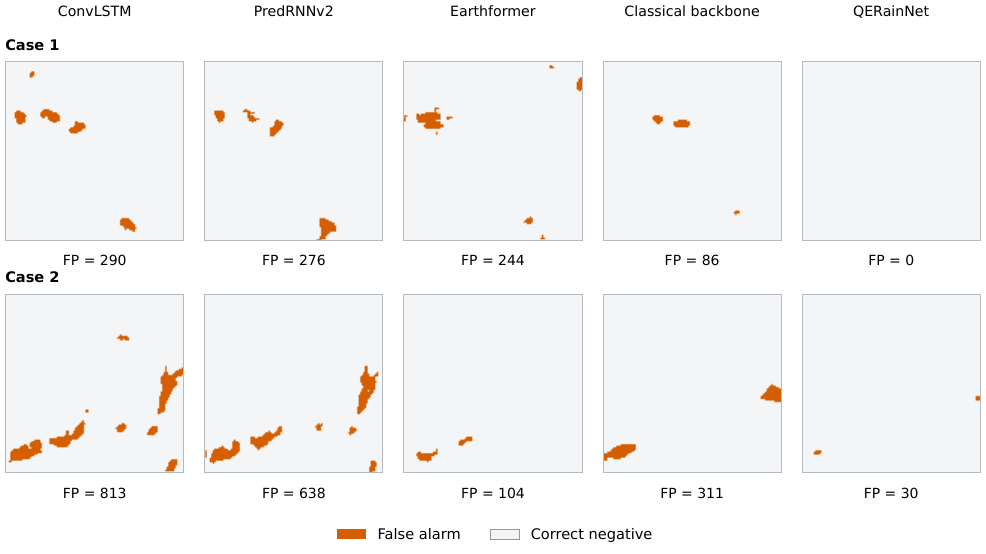}
\caption{No-event cases: full-domain false alarms.}
\label{fig:case_noevent}
\end{subfigure}
\vspace{2mm}
\begin{subfigure}[t]{0.975\textwidth}
\centering
\includegraphics[width=\textwidth]{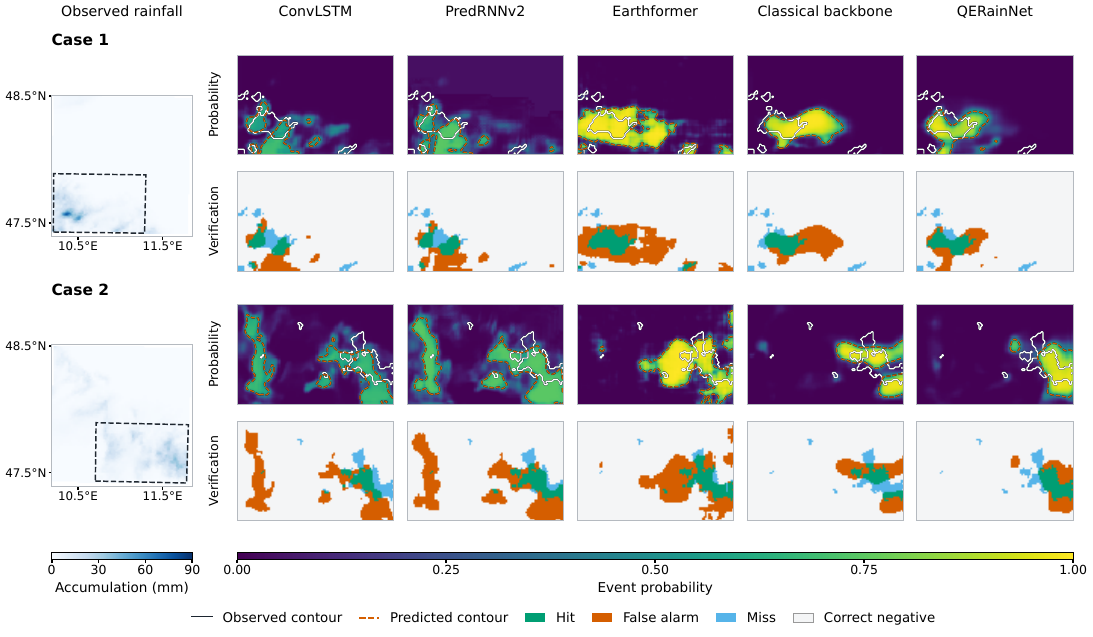}
\caption{Event cases: geographical context and spatial detail.}
\label{fig:case_event}
\end{subfigure}
\caption{Case comparisons at $\tau=20\,\mathrm{mm}$ and $p_{\mathrm{thr}}=0.5$. (a) Full-domain false-alarm maps for the no-event cases on 27 and 28 July 2024; FP denotes the number of false-alarm pixels. (b) Event cases on 31 July and 14 August 2024. The left column shows observed 1-hour rainfall accumulation, with dashed boxes delimiting the common $88\times56$-cell detail windows used for all models. Upper and lower rows show event probabilities and contingency maps, respectively. Green, orange, blue, and pale gray denote hits, false alarms, misses, and correct negatives. White solid contours with dark edging mark observed events; orange dashed contours mark predicted events.}
\label{fig:qualitative_cases}
\end{figure*}

To complement the test-set aggregate metrics, Figure~\ref{fig:qualitative_cases} compares the two no-event cases and two event cases reported in Table~\ref{tab:case_metrics}, with $\tau=20\,\mathrm{mm}$ and $p_{\mathrm{thr}}=0.5$. For the no-event cases, full-domain false-alarm maps show the locations and numbers of spurious detections. For the event cases, full-domain observed rainfall provides the spatial context for enlarged comparisons of the predicted convective cores and event boundaries.

The event-detail windows measure $88\times56$ grid cells (columns $\times$ rows). Their positions are determined solely from the bounding boxes of the observed events, without using model predictions, and the windows contain all 312 and 345 observed event pixels in the respective cases. All models are displayed over the same window for each case and share a common probability scale. The case-level metrics in Table~\ref{tab:case_metrics} are calculated over the full $128\times128$ domain, rather than the displayed detail windows.

In both no-event cases, every positive prediction is a false alarm. In the first case, ConvLSTM, PredRNNv2, Earthformer, and the classical backbone produce 290, 276, 244, and 86 false-alarm pixels, respectively, whereas QERainNet produces no positive predictions. In the second case, the corresponding counts are 813, 638, 104, and 311, compared with 30 for QERainNet. QERainNet thus produces the fewest false-alarm pixels in both cases, indicating more effective suppression of spurious detections under these no-event conditions. This observation is consistent with the role of QuantumSE in suppressing background responses.

For the event cases, the central challenge is to cover the observed heavy-rainfall regions while limiting expansion into surrounding non-event pixels. The enlarged views show that Earthformer achieves a high detection probability but also predicts substantially expanded event regions, resulting in additional false alarms. ConvLSTM and PredRNNv2 miss parts of the observed events while producing positive predictions elsewhere. The classical backbone yields more spatially concentrated predictions, although boundary expansion and incomplete event coverage remain evident.

QERainNet achieves the highest CSI in both cases, reflecting a favorable balance between event coverage and false-alarm control. Its predictions still contain misses and false alarms, but they limit expansion into some non-event areas within the displayed windows. Together with the quantitative comparisons, these spatial results support the interpretation that the proposed quantum modules improve event selectivity rather than merely increasing the frequency of positive predictions.

\subsubsection{Ablation Study}
\label{subsec:ablation}
To isolate the contributions of the proposed modules, we conduct an ablation study at the most difficult threshold $\tau=20\,\mathrm{mm}$. The evaluated configurations comprise the classical backbone, the backbone with a classical Bridge, the backbone with QuantumBridge, the backbone with QuantumSE, and the full QERainNet model.

The classical Bridge flattens the bottleneck features and projects them to four dimensions, followed by a $4\rightarrow8\rightarrow4$ multilayer perceptron with SiLU activation. A subsequent projection to the channel dimension and a sigmoid activation produce channel weights $\mathbf{g}$. Its output uses the same modulation form as QuantumBridge, $X'=X\odot[1+\lambda(2\mathbf{g}-1)]$, where $\lambda$ is a learnable scalar initialized to zero. The classical Bridge takes flattened features as input, whereas QuantumBridge uses the top four channel-wise spatial variance values; this ablation therefore compares two complete bottleneck modules.

\begin{table}[h]
  \centering
  \caption{Impact of quantum modules on heavy rainfall event verification performance and parameter scale. All variants retain classical SE unless QuantumSE is specified; Bridge denotes the classical bottleneck module, and QERainNet combines QuantumSE and QuantumBridge.}
  \label{tab:ablation}
  \begin{adjustbox}{width=0.7\textwidth}
  \begin{tabular}{l c c c c}
    \toprule
    Model & CSI$\uparrow$ & POD$\uparrow$ & FAR$\downarrow$ & Params (M) \\
    \midrule
    RainNet & 0.0820 & 0.3084 & 0.8996 & 20.224 \\
    RainNet + Bridge & 0.0821 & 0.2131 & 0.8823 & 20.255 \\
    RainNet + QuantumBridge & 0.0879 & 0.2524 & 0.8812 & 20.227 \\
    RainNet + QuantumSE & 0.0890 & 0.2308 & $\bm{0.8735}$ & 17.329 \\
    QERainNet & $\bm{0.0922}$ & $\bm{0.3276}$ & 0.8863 & 17.331 \\
    \bottomrule
  \end{tabular}
  \end{adjustbox}
\end{table}

Table~\ref{tab:ablation} reveals three clear patterns. First, the classical bridge provides essentially no CSI gain and even reduces POD, suggesting that a purely classical bottleneck remapping is not sufficient for this highly imbalanced event-segmentation task. Second, QuantumBridge improves CSI and FAR, indicating that bottleneck-level quantum modulation helps enhance discriminative semantics and limit false-alarm diffusion. Third, QuantumSE achieves the lowest FAR and simultaneously reduces the parameter count, showing that its contribution is not based on parameter inflation. When both modules are combined, the full QERainNet model reaches the best CSI and POD, demonstrating complementary effects between encoder-side recalibration and bottleneck semantic enhancement.

\begin{figure}[!htbp]
  \centering
  \includegraphics[width=\linewidth]{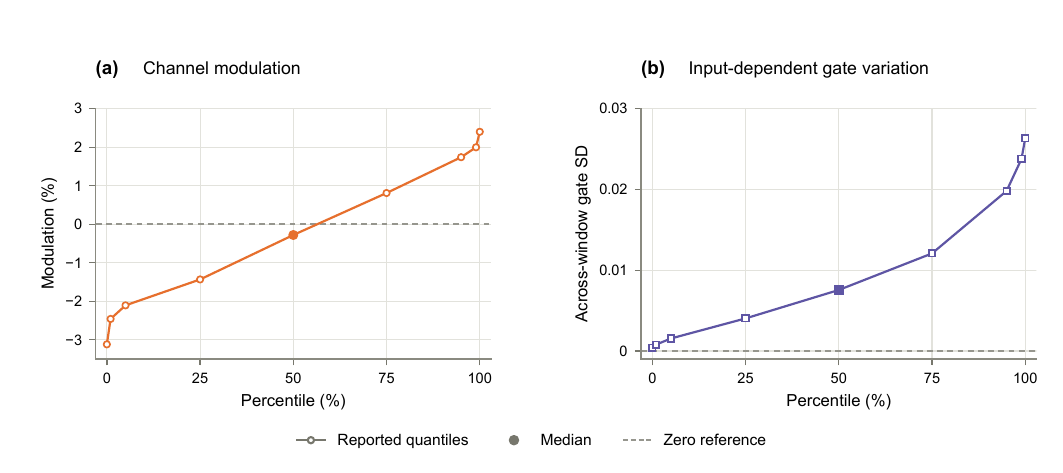}
  \caption{Full-test characterization of QuantumBridge modulation. (a) Quantiles of the relative channel modulation, $100\lambda(2g-1)$, pooled over 11,130 test samples and 448 bottleneck channels. Negative and positive values denote suppression and enhancement, respectively. (b) Quantiles across the 448 channels of the population standard deviation (SD) of $g$ over all test samples. Open markers indicate the reported percentiles (0, 1, 5, 25, 50, 75, 95, 99, and 100); filled markers highlight the medians. Connecting lines guide the eye. Dashed lines denote zero. Results use the fixed trained model and ideal-circuit simulation. Percentiles describe empirical variation, not confidence intervals; overlapping test windows are not independent experimental replicates.}
  \label{fig:bridge_diagnostics}
\end{figure}

To characterize the learned behavior of QuantumBridge, we analyze its gating outputs over all 11,130 test samples using ideal-circuit simulation (Figure~\ref{fig:bridge_diagnostics}). With the trained parameter $\lambda=-0.08664$, the relative channel modulation, $100\lambda(2g-1)$, ranges from $-3.12\%$ to $2.40\%$, with a median of $-0.28\%$. The distribution spans both negative and positive values, indicating channel suppression and enhancement, respectively (Figure~\ref{fig:bridge_diagnostics}a). To distinguish input-dependent gating from fixed channel reweighting, we further compute the standard deviation of each channel's gate value across all test samples. These standard deviations are nonzero across all 448 channels, with a median of 0.00755 (Figure~\ref{fig:bridge_diagnostics}b). Together, these results show that the trained bridge departs from its initial identity mapping and produces modest, input-dependent channel modulation.

\subsection{Real-Hardware Results}
\label{sec:real_hw}
The results above are obtained primarily with quantum simulation. Real superconducting hardware differs from simulation in three important ways: it is affected by decoherence and readout noise, it requires topology-aware compilation and gate decomposition, and it introduces finite-shot sampling variance. All three factors can perturb the quantum feature branch and, in principle, degrade downstream event-verification metrics.

To evaluate transferability to real hardware, we deploy the trained model on the Tianyan-176 superconducting quantum computer system for end-to-end inference. Tianyan-176 is a 176-qubit gate-model superconducting platform accessible through the Tianyan quantum cloud~\citep{group2025tianyan}. The test protocol matches the simulation setting at $\tau=20~\mathrm{mm}$ and $p_{\mathrm{thr}}=0.5$. A total of 11,130 test samples are processed on the real machine.

Real-hardware inference follows a hybrid quantum--classical workflow. The classical encoder, decoder, and projection layers run on classical computing resources, while the quantum branch uses a submission interface for circuit construction, job submission, and result retrieval. Measurement probabilities are used to estimate the Pauli-$Z$ expectation value of each logical qubit, and the resulting quantum features are returned to the classical network for channel modulation. Each quantum circuit was executed with 5,000 shots.

\begin{table}[h]
  \centering
  \caption{Comparison of inference results between the real hardware and the simulator.}
  \label{tab:tianyan176_real}
  \resizebox{0.45\columnwidth}{!}{%
  \begin{tabular}{lccc}
    \toprule
    Backend & POD & FAR & CSI \\
    \midrule
    Tianyan-176 & 0.3316 & 0.8868 & 0.0922 \\
    \midrule
    Simulator & 0.3276 & 0.8863  & 0.0922 \\
    \bottomrule
  \end{tabular}
  }
\end{table}
\noindent
As shown in Table~\ref{tab:tianyan176_real}, the real-hardware results are very close to those obtained in simulation, and CSI remains unchanged at the reported precision. This should be interpreted cautiously. It does not imply that hardware noise is negligible; rather, it suggests that under the current shallow-circuit design and fusion mechanism, the quantum branch acts as a controlled modulator whose perturbations do not materially change the final dense discrimination statistics.

Three factors likely contribute to this robustness. First, the classical encoder--decoder remains the dominant representation engine, so small perturbations in quantum readout do not directly determine the final decision. Second, the circuit depth and entangling-gate count are intentionally limited, which reduces error accumulation. Third, final evaluation is based on aggregated contingency statistics over a large number of pixels and samples, so small local fluctuations may average out. Within these constraints, the experiment provides preliminary evidence that the proposed quantum modulation mechanism is deployable on current NISQ devices.

\section{Conclusions}
\label{sec:conclusion}
This paper presented QERainNet, a hybrid quantum-classical framework for pixel-level segmentation of hourly heavy rainfall threshold events from radar data. The central idea is to preserve a scalable classical encoder--decoder for dense spatial modeling while using parameterized quantum circuits as compact feature-modulation operators. Within this framework, QuantumSE recalibrates encoder channels to suppress background-dominated responses, and QuantumBridge enhances bottleneck semantics that are critical for rare-event discrimination.

Experiments on RADKLIM/RADOLAN radar precipitation data from southern Germany show that QERainNet achieves higher CSI and lower FAR than the recurrent and Transformer-based baselines at all evaluated thresholds. Its performance is particularly noteworthy at the most challenging threshold of $20\,\mathrm{mm}$: relative to the classical backbone, CSI improves by approximately $12.4\%$, accompanied by higher POD and lower FAR. Probability-threshold analysis, ablation experiments, and qualitative case studies at this rainfall threshold further support the effectiveness of the proposed framework in identifying rare heavy rainfall events.

From a methodological perspective, the study suggests that the most promising role of small quantum circuits in dense meteorological prediction is not full replacement of the classical backbone, but targeted enhancement of feature interaction and channel selection at the points where rare-event information is most fragile. The real-hardware experiment on Tianyan-176 further provides preliminary evidence that such a design can be transferred to a noisy superconducting platform without obvious loss of aggregate verification skill under the current circuit depth.

Several promising research directions can be pursued in future work. First, although the largest relative CSI improvement over Earthformer is observed at 20 mm, the operating-point sensitivity at intermediate thresholds still deserves further study. Second, the current QuantumBridge uses a simple statistical summary and Top-$k$ channel selection strategy, which may miss more complex event signatures. Third, the present real-hardware validation is still limited to shallow circuits and a specific deployment configuration. Future work will focus on improved probability calibration, more adaptive bottleneck summarization, broader baseline comparisons, and a deeper study of robustness under hardware noise and circuit scaling.

\section*{Acknowledgments}
The authors would like to thank all colleagues and collaborators who provided support in data preparation, model validation, manuscript revision, and experimental implementation during this study.

\section*{Declaration of competing interests}
The authors declare that they have no known competing financial interests or personal relationships that could have appeared to influence the work reported in this paper.

\bibliographystyle{plainnat}
\bibliography{camouflage}

\end{document}